\pdfoutput=1
\documentclass[sigplan,10pt,nonacm,balance=false]{acmart}
\usepackage{xspace}
\usepackage{amsmath}
\usepackage{booktabs}
\usepackage{array}
\usepackage{graphicx}
\usepackage{algorithm}
\usepackage{algpseudocode}
\usepackage{flushend}
\graphicspath{{figures/}}
\setcopyright{none}
\acmConference{}{}{}
\acmDOI{}
\acmISBN{}

\newcommand{\sys}{GhostCake\xspace}
\begin{document}

\title{\sys: Your GPU Doesn't Need the Recurrent State}
\author{Feiyang Wu}
\email{fywu25@stu.pku.edu.cn}
\affiliation{\institution{Peking University}\city{Beijing}\country{China}}
\author{Zhuoran Li}
\email{zhuoranli@stu.pku.edu.cn}
\affiliation{\institution{Peking University}\city{Beijing}\country{China}}
\author{Youwei Zhuo}
\email{youwei@pku.edu.cn}
\affiliation{\institution{Peking University}\city{Beijing}\country{China}}
\begin{abstract}
High-throughput LLM decoding relies on batching concurrent requests to amortize fixed per-step weight-read and kernel-launch costs.
Sparse linear attention improves long-context recall with large per-request state, which can reach gigabytes in Sparse Delta Memory (SDM), while touching few rows per token.
Keeping these large states in GPU memory restricts batch size and leaves compute idle, making host memory attractive because each token touches so little state.
Yet offloading strategies built for append-only key-value caches face a different tradeoff here: every token modifies old rows in place, touches little data, and runs a model-specific GPU kernel.
We present \sys, a serving system and compiler that turns host memory into decode concurrency while some states stay on the GPU.
All requests share one decode step, and pinned CPU threads update host rows in place, returning output dependencies before deferred writes.
A compiler derives this split CPU update directly from each model's compiled GPU kernel, reproducing its bit-level outputs across tiers.
On a consumer GPU, offloading lifts our larger SDM model to 4.5$\times$ full-GPU decoding throughput and our smaller SDM model to 2.2$\times$.
Under random arrivals at a tight token-latency target, a server running the larger SDM model accepts 7.55$\times$ queueing goodput.

\end{abstract}
\maketitle
\pagestyle{plain}
\section{Introduction}\label{sec:intro}

Large language models now serve agentic workflows and whole codebases across very long contexts.
With full attention, prefill computation grows quadratically with sequence length, while the key-value cache grows linearly and is read on every decode token~\citep{kimilinear2025}.
Because high-throughput decoding relies on batching concurrent requests, that growing per-request memory directly caps batch size and throughput.
At extreme context lengths, the cache of a single request exceeds the memory of a high-capacity GPU.
Sparse attention lowers per-token compute by attending to selected entries, yet the cache itself does not shrink~\citep{echo2026}.
Even across a multi-GPU node, a sparse-attention worker still hits strict context-capacity limits~\citep{echo2026}.
Sliding-window attention caps cache memory but forgets tokens outside its window~\citep{nsd2026}.

Linear attention replaces the growing cache with a fixed-size recurrent state, bounding both memory and decode work per token.
Recent hybrid models such as Kimi Linear~\citep{kimilinear2025} use dense linear attention in most layers alongside periodic full attention.
Because every token overwrites a dense state completely, its size stays small and long-range recall suffers~\citep{kimilinear2025}.
Sparse linear attention, including Sparse Delta Memory (SDM)~\citep{sdm2026}, Native Sparse DeltaNet (NSD)~\citep{nsd2026}, and RAM-Net~\citep{ramnet2026}, stores a large table of rows and touches only a few per token.
At matched parameters and compute, SDM substantially narrows the long-context recall gap to full attention~\citep{sdm2026}.
NSD similarly delivers large long-context recall gains~\citep{nsd2026}, and RAM-Net improves fine-grained long-range retrieval over recurrent baselines~\citep{ramnet2026}.

\begin{figure}[t]
\centering
\includegraphics[width=\columnwidth]{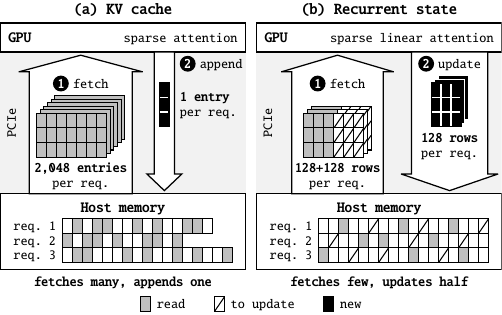}
\caption{Per-layer transfers when the GPU works on copies: DeepSeek-V3.2 (a) and SDM-1.4B (b). Schematic.}
\label{fig:challenge}
\end{figure}

Large per-request states quickly exhaust GPU memory and shrink the decode batch.
In gigabyte-scale SDM models, a consumer GPU holds only a handful of concurrent states, detailed in Section~\ref{sec:background}.
Every decode step reads all model weights and launches all kernels once, regardless of batch size.
With so few requests, this fixed cost dominates nearly the entire decode step.
The GPU has ample compute slack for more requests, yet no memory to hold their states.

Offloading states to host memory is the natural answer, since each SDM token touches only a tiny fraction of its state.
Today's systems do not turn that host memory into larger batches.
SDM's released code keeps all states on the GPU, and serving engines such as SGLang cap concurrency at the GPU state pool~\citep{sglang2024}.
NSD lets GPU kernels read and update host pages over PCIe, saving most GPU state memory while preserving throughput~\citep{nsd2026}.
However, it runs no more requests than fit on the GPU, and reading SDM's small rows over PCIe falls below full-GPU speed.
For key-value caches, two offloading strategies dominate.
One copies selected entries to the GPU~\citep{infinigen2024,sparseserve2025,hisparse2026,echo2026}.
The other runs CPU attention off the GPU's critical path.
NEO adds a second GPU batch~\citep{neo2025,flexgen2023}, APEX lags CPU results by one step~\citep{apex2025}, and DualPace and Chorus use separate CPU schedules~\citep{dualpace2026,chorus2026}.
Both exploit key-value cache properties: old entries never change, tokens read many entries, and every model shares one attention operator.
Sparse recurrent states differ on all three points.

Figure~\ref{fig:challenge} illustrates the first difference in workload.
First, old rows change: sparse attention reads many cached entries per layer and appends a new one, whereas SDM reads a small set of rows and overwrites just as many.
Second, a token touches very little data regardless of state size or context length, so a CPU completes the output-critical work quickly.
Third, every model defines its own update, shipped only as a GPU kernel rather than a shared CPU library operator.
A token therefore touches little enough for offloading to pay, yet modifies enough of it to shift the trade-offs.

Those workload differences change the trade-offs directly.
Because rows change, copying must fetch both read and written rows and return modified ones, lengthening every decode step.
Because the CPU produces the GPU-visible outputs in a small fraction of a step, the GPU can simply wait rather than paying the fixed step cost twice for a second batch.
Section~\ref{sec:bg_implications} quantifies those output-critical CPU shares separately from deferred writes.
Because updates differ per model, moving them to the CPU requires per-model code, and composing PyTorch CPU operators runs slower than copying rows.
We built both key-value strategies for SDM inside the same runtime.
Both unlock offloading gains over the full GPU, yet both leave substantial throughput behind.

We present \sys, which combines GPU execution with host-memory state so the GPU decodes from states outside GPU memory.
\sys keeps overflow states in host memory and makes one design choice for each workload difference.
It updates host rows in place on the CPU so zero state rows cross the link.
It keeps all requests in one batch while the GPU waits briefly, computing output dependencies before deferred writes.
Finally, it compiles the CPU update directly from each model's compiled GPU kernel so host and GPU execution produce identical bits.
Section~\ref{sec:evaluation} reports the full throughput, latency, and multi-GPU results across multiple sparse linear attention models.

Our contributions fall into two levels, separating the gain of enabling offloading from the added benefit of our update mechanism and compiler:
\begin{itemize}
\item \textbf{Offloading that turns host memory into throughput.} \sys decodes GPU and host requests in one batch and starts new host requests through single-layer GPU buffers. On a consumer GPU, decoding throughput rises to 4.5$\times$ full GPU on our larger SDM model and 2.2$\times$ on our smaller SDM model. At a tight token-latency target, a server running the larger SDM model accepts 7.55$\times$ queueing goodput, because scarce GPU slots must stay mostly idle for arrivals. Gains shrink on higher-capacity GPUs where many states already fit.
\item \textbf{An in-place CPU update mechanism for changing states.} Updating rows on the CPU in one batch eliminates row fetches and extra fixed step costs. Our copying-rows baseline reaches 4.0$\times$ on the larger SDM model and 1.5$\times$ on the smaller one. In-place CPU updates supply the remaining gain on the larger model and over half the net gain on the smaller one. They also widen serving gains under tight latency targets and turn high-capacity GPU execution from a loss into a gain.
\item \textbf{A compiler from GPU kernel to exact CPU update.} \sys traces each compiled Parallel Thread Execution (PTX) kernel and slices output dependencies ahead of deferred writes. It places approximate GPU work behind a minimum-byte cut. It supports SDM, NSD, and RAM-Net without model edits and reproduces exact bits, while refusing dense models such as Gated Linear Attention (GLA).
\end{itemize}

\section{Background and Motivation}\label{sec:background}

Section~\ref{sec:intro} showed that keeping sparse recurrent states in host memory pays.
This section models a decode step to show when offloading pays, frames each design choice around one term, and lists three challenges.

\begin{table*}[t]
\caption{Per-request state size $S$ and per-token bytes $V$. Attention appends new entries without modifying old ones.}
\label{tab:state_use}
\centering
\small
\setlength{\tabcolsep}{6pt}
\begin{tabular}{@{}l r c r r r r@{}}
\toprule
\textbf{Model} & \textbf{State $S$ (GB)} & \textbf{Grows} & \textbf{Read (MB)} & \textbf{Changed (MB)} & \textbf{Total $V$ (MB)} & \textbf{$V/S$ (\%)} \\
\midrule
Full attention, Llama-3-8B, 33,000 tokens & 4.30 & Yes & 4,300.0 & -- & 4,300.0 & 100.00 \\
Sparse attention, DeepSeek-V3.2, 33,000 tokens & 2.30 & Yes & 144.0 & -- & 144.0 & 6.00 \\
SDM-7B & 4.30 & No & 4.2 & 4.2 & 8.4 & 0.20 \\
SDM-1.4B & 1.60 & No & 1.6 & 1.6 & 3.1 & 0.20 \\
NSD-1.3B & 3.20 & No & 0.8 & $\le$0.8 & $\le$1.6 & 0.05 \\
RAM-Net-1.3B & 0.22 & No & 1.7 & 1.7 & 3.5 & 1.60 \\
\bottomrule
\end{tabular}
\end{table*}

\begin{figure*}[t]
\centering
\includegraphics[width=\textwidth]{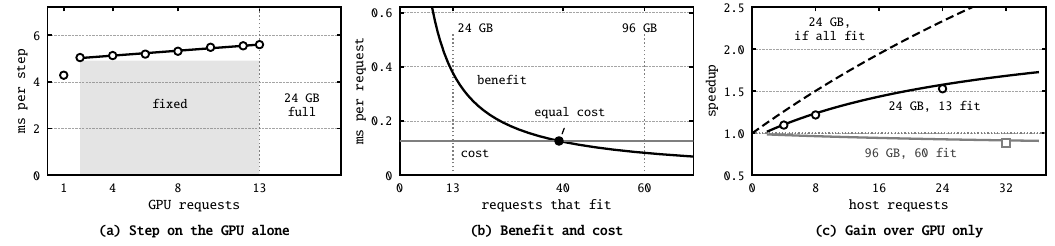}
\caption{When host memory pays (SDM-1.4B): (a) GPU-only steps, (b) benefit vs.\ fetch cost, and (c) speedup (lines: Eq.~\ref{eq:step}, dots: measured, dashed: modeled all-fit).}
\label{fig:when_offloading_pays}
\end{figure*}

\subsection{Sparse Recurrent States}\label{sec:bg_states}

Linear attention replaces the growing key-value cache with a fixed-size state updated on every token.
Dense linear attention~\citep{gla2023} keeps a small matrix state and overwrites all entries per token, so old facts collide.
Sparse linear attention, including SDM~\citep{sdm2026}, NSD~\citep{nsd2026}, and RAM-Net~\citep{ramnet2026}, keeps a large table where each token addresses a small, fixed row subset.
Memory layers sit between ordinary layers: SDM-1.4B has 6 among 24, and SDM-7B has 8.
Every request starts from a learned initial state $M_0$ and owns a private state of constant size from first token to last.

Table~\ref{tab:state_use} compares state size $S$ and per-token bytes $V$.
Each request and head stores a table of rows.
In SDM, each row occupies 2 KB.
In NSD, the FP32 session table uses 8 KiB pages, whereas the shared BF16 base table uses 4 KiB pages.
Each token selects rows to read and change.
The output is a weighted sum of read rows.
Each changed row scales its old value and adds part of a new row.
The next layer waits only for the output; changes finish before the next token.
Because row counts are fixed, $S$ and $V$ vary independently.
Full attention~\citep{llama3_2024} sets $V = S$, while sparse attention~\citep{deepseekv32_2025} reads part of the cache and appends without modifying old entries.

\subsection{Cost-Benefit Analysis}\label{sec:bg_cost}

A decode step running $g$ GPU requests and $h$ host requests takes
\begin{equation}\label{eq:step}
T = F + a(g + h) + s + hc.
\end{equation}
Here $F$ is the fixed cost for reading weights and launching kernels, and $a$ is the GPU work per request.
The term $s$ is the per-step handover wait across all memory layers, independent of $h$.
The term $c$ is the extra wait added for each host request.
When $G$ requests fill GPU memory, each carries $F/G$ of fixed cost.
A host request needs no GPU state slot, so with enough host requests to amortize $s$, throughput rises whenever
\begin{equation}\label{eq:pay}
c < \frac{F}{G}.
\end{equation}
Like the five-minute rule~\citep{gray1987} applied to a batch, this weighs off-tier cost against saved fast memory.
When the GPU is full, a host request raises throughput whenever its added wait stays below a GPU request's share of $F$.
For SDM-1.4B on a 24 GB GPU, $F = 5.0$ ms of a 5.6 ms full step, giving $F/G = 0.38$ ms.

Figure~\ref{fig:when_offloading_pays}a plots measured SDM-1.4B steps on the 24 GB GPU alone.
Thirteen requests take 5.60 ms versus 4.28 ms for one, delivering 13$\times$ tokens in 1.31$\times$ time.
Fitting 2 to 13 requests yields $F = 4.95$ ms, rounded to 5.0 ms below, or 89\% of the full step.
One request beats $F$, so $F$ is an intercept, not a zero-request floor.
SDM-7B fits 2 requests in 17.9 ms, 97\% fixed; SDM-1.4B on a 96 GB GPU fits 60, 51\% fixed.
Fewer fitting requests make each added request worth more.

If rows cross a link of bandwidth $B$ before the GPU updates them, $s$ is small and $c = V/B$.
With $G = M/S$ for GPU state memory $M$, Equation~\ref{eq:pay} becomes
\begin{equation}\label{eq:ratio}
\frac{V}{S} < \frac{BF}{M}.
\end{equation}
A token must touch a smaller share of its state than the share of GPU state memory the link moves during $F$.
Figure~\ref{fig:when_offloading_pays}b shows equal cost for SDM-1.4B.
The 24 GB GPU uses $F = 5.0$ ms and $B = 25$ GB/s; the 96 GB GPU uses $F = 3.7$ ms and $B = 34$ GB/s.
Both cross near 40 requests, so one pair of lines serves both.
SDM uses 0.2\% of its state per token, below the 0.6\% limit on 24 GB and above the 0.13\% limit on 96 GB.
RAM-Net-1.3B uses 1.6\% against a 0.5\% limit on 24 GB where 100 states fit, so offloading fails there.
Full-attention KV caches use 100\%.
Across all four measured SDM regimes, comparing $V/S$ against $BF/M$ tracks row-copying speedups closely.
On the 24 GB GPU, SDM-7B uses 0.20\% against a 5.1\% limit, matching expected and measured 3.99$\times$ gains.
SDM-1.4B on 24 GB faces a 0.59\% limit, expecting 1.58$\times$ and measuring 1.53$\times$.
On the 96 GB GPU, SDM-7B uses 0.20\% against 0.32\%, expecting 1.16$\times$ and measuring 1.17$\times$.
SDM-1.4B on 96 GB faces a 0.13\% limit, expecting 0.91$\times$ and measuring 0.88$\times$.
Full-attention Llama-3-8B at 4,096 tokens faces a 6\% limit over PCIe and 27\% at CPU memory bandwidth, far below its 100\% usage.
Neither tier therefore yields a meaningful gain for full attention, matching our 1.00$\times$ measurement.
Figure~\ref{fig:when_offloading_pays}c tests Equation~\ref{eq:step} against our own row-fetching implementation modeled after SparseServe~\citep{sparseserve2025}, yielding one GPU slot for buffers.
It matches all 11 SDM batches across both GPUs within 5\%, including both losses.
On RAM-Net, it overpredicts by up to 39\% by omitting per-head cost across 25 layers and 32 heads.
The dashed line sets $c = 0$ to model a 24 GB GPU if all states fit.
It reaches 2.3$\times$ at 36 requests, representing the upper opportunity that offloading tries to capture.
That dashed ceiling is modeled rather than measured at SDM's state size; the gap from 1$\times$ to dashed shows fixed-cost sharing, and from dashed to solid shows PCIe fetch cost.

Host requests also lengthen steps for the whole batch.
Under latency target $L$, Equation~\ref{eq:step} bounds $h \le (L - F - ag - s)/(a + c)$, so smaller $c$ enlarges feasible batches.
For SDM-1.4B with $g = 12$, $F = 4.95$ ms, $a = 0.05$ ms, and $L = 10$ ms, 4.45 ms remain ignoring $s$.
Fetching $V = 3.15$ MB at 25 GB/s gives $c = 0.126$ ms and $a + c = 0.176$ ms, fitting at most 25 host requests.
Cutting $c$ threefold to 0.042 ms lowers $a + c$ to 0.092 ms and raises the modeled limit to 48 host requests.

\subsection{Design Implications}\label{sec:bg_implications}

Each design decision changes one term of Equation~\ref{eq:step}.
First, target $c$: move rows or move the update.
Updates require old rows, so $V$ includes both read and changed rows, and changed rows return later.
Yet SDM update inputs and outputs total 5 KB per head and token, versus 256 KB of rows.
Updating on the CPU replaces link bandwidth $B$ with host-memory row bandwidth: 67 and 94 GB/s versus 25 and 34 GB/s, roughly 3$\times$ faster.
Ignoring $s$, equal cost shifts from 40 requests past 100, beyond the 60 fitting on 96 GB.
Section~\ref{sec:evaluation} measures 60 states; the price is $s$ in every memory layer.

Second, target $F$: hide the wait with a second batch, or accept it.
Two batches remove $hc$ by overlapping CPU work~\citep{flexgen2023,neo2025} but pay $F$ twice, paying only when $s + hc > F$.
A 4,096-token KV cache reads 537 MB at 115 GB/s, or 4.7 ms against $F = 17.3$ ms, so four host requests suffice.
In SDM-1.4B, 24 host requests need 1.2 ms of total CPU work against $F = 5.0$ ms.
One batch therefore wins, and ordering CPU work matters because the GPU waits only for output dependencies.
Measured CPU answer time confirms how short that critical path is for sparse states.
On the RTX 4090, answer compute takes 0.62 of 7.06 ms for SDM-1.4B at 12+24 requests, or 9\% of the step.
For SDM-7B at 2+8 requests, it takes 0.52 of 19.67 ms, or 3\% of the step.
On the H20, CPU answer compute spans 7\% to 16\% of each step across batches of 32 to 128 host requests.
These fractions measure only CPU time to produce GPU-visible outputs, excluding deferred writes, handover, and link latency.
By contrast, heavier host-side attention leaves the GPU idle over 60\% to 90\% of the time in Mosaic~\citep{mosaic2026}.
In Chorus~\citep{chorus2026}, offloading experts adds 196\% to 216\% 99th-percentile wait relative to GPU expert execution.

Third, target $G$: hold whole states, or cache hot rows on the GPU.
Caches lower $c$ on hits but displace whole states from $G$.
CPU updates send 2\% of SDM's row bytes, namely 5 KB of 256 KB, so a cache needs a 98\% hit rate to match that traffic.
On trained RAM-Net-340M weights, a 10\% cache serves 83\% of rows and 98\% requires 40\%.
We built no row cache, and RAM-Net reuse says nothing about SDM or NSD, whose weights are unreleased.
Thus \sys stores whole states on the GPU and leaves remaining states in host memory.

\subsection{Design Challenges}\label{sec:bg_challenges}

Three challenges follow.
First, split execution in Section~\ref{sec:design_split} must coordinate both processors inside every memory layer with small $s$ and $c$.
The CPU must finish output dependencies before the GPU waits and complete all writes before the next token.
Second, batch composition and prompt starts in Sections~\ref{sec:design_batch} and~\ref{sec:design_start} must manage $h$ without stalling active requests.
The server decides request by request whether another host request pays within latency targets, and runs prompts on a full GPU without holding a full state slot.
Third, update equivalence in Section~\ref{sec:compiler} must derive CPU code from each model's GPU kernel so the CPU continues GPU-initialized states with identical bits.

\section{Design}\label{sec:design}

This section solves the first two challenges from Section~\ref{sec:bg_challenges}.
It describes split execution across both processors, mixed batch composition, and host-memory prompt starts.
Section~\ref{sec:compiler} covers generating exact CPU code from a GPU kernel.

\begin{figure}[t]
\centering
\includegraphics[width=\columnwidth]{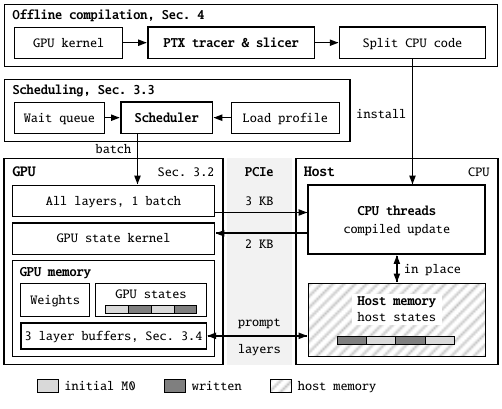}
\caption{Overview of \sys: the GPU runs all layers for one batch while each state is updated where it lies.}
\label{fig:system}
\end{figure}

\subsection{Overview}\label{sec:design_overview}

Every request in \sys owns a state in GPU memory or host memory and stays there until completion.
All active requests share one decode step on the GPU for embeddings, projections, and feed-forward layers.
Only the sparse recurrent state update executes where each state resides.
The model's GPU kernel updates GPU requests, and generated CPU code updates host requests in place.

Figure~\ref{fig:system} organizes \sys into three lifecycle phases.
At install time, the compiler translates the GPU state kernel into split CPU code, as detailed in Section~\ref{sec:compiler}.
At load time, \sys profiles a few batches to estimate Equation~\ref{eq:step} and pick the fastest CPU loop variants.
At runtime, the scheduler selects the batch before each step, as in Section~\ref{sec:design_batch}.
New host requests stream prompts through layer buffers, as in Section~\ref{sec:design_start}.
The runtime then executes each step across both processors, as in Section~\ref{sec:design_split}.

\begin{figure}[t]
\centering
\includegraphics[width=\columnwidth]{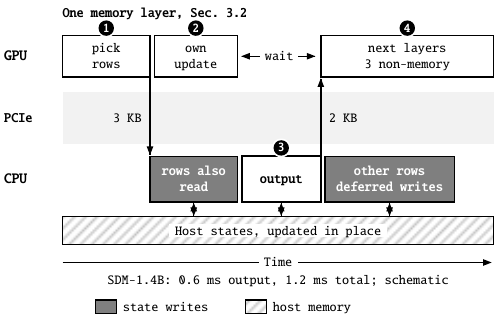}
\caption{One memory layer timeline: the CPU returns outputs first and finishes deferred writes later.}
\label{fig:memory_layer}
\end{figure}

\subsection{Split Execution}\label{sec:design_split}

In SDM and NSD, routing picks read and write rows before touching state.
RAM-Net reads one scalar per row during its kernel, handled in Section~\ref{sec:compiler}.
Because routing needs only the token activation, the GPU computes row indices, weights, and candidate new rows for the whole batch.
Each host request sends one message per head instead of pulling rows.
For SDM-1.4B, sending takes 3 KB and returning outputs takes 2 KB, against 262 KB of rows per head.

Figure~\ref{fig:memory_layer} traces one memory layer in four steps.
In step 1, the GPU picks rows for all requests and writes host messages into mapped host memory.
In step 2, the GPU updates its own GPU requests using the model's kernel.
In step 3, CPU threads compute host outputs while the GPU waits only for unfinished outputs.
In step 4, the GPU merges both output sets and proceeds into later layers while the CPU finishes remaining row updates.
Running GPU updates in step 2 overlaps part of the CPU work and shrinks the exposed wait.
Even if the CPU finishes the output during step 2, the GPU proceeds without waiting at all.

Two ordering invariants keep execution exact without forcing the GPU to wait for the full update.
Within a token, any row that is both changed and read must receive its new value before contributing to the output sum.
Across tokens, all row changes for a layer must finish before the next token reaches that same layer.
The CPU checks read-write overlap per token.
When read and write rows are disjoint, it computes the output directly and defers the entire write path.
When any row overlaps, it computes the shared write residual and updates overlapping rows before replying, deferring only the remaining row writebacks.
Those deferred writes execute while the GPU runs the next three ordinary layers between memory layers.
In SDM's published example, only 3\% of read rows are also changed by the same token.
For SDM-1.4B with 12 GPU and 24 host requests, outputs finish in 0.6 ms per step and full updates finish in 1.2 ms.
Both fit comfortably inside a 7.0 ms decode step.
If a CPU update finishes late, the GPU simply waits longer at the next memory layer, keeping results identical.
Section~\ref{sec:evaluation} measures the small incremental gain of ordering outputs first at 32 threads.

To keep handover cost $s$ tiny across six to eight memory layers, the step runs inside one captured CUDA graph.
Instead of leaving the graph for host callbacks, GPU kernels raise flags in mapped host memory.
Pinned CPU threads poll those flags, run their updates, and raise completion flags.
Each memory layer owns a pinned host control block carrying a monotonically increasing step counter.
That monotonic sequence prevents races between consecutive tokens without tearing down the graph.
After writing host messages, the GPU advances the layer launch counter and runs its own state updates.
A lightweight device kernel then polls the matching completion counter only while host outputs remain unfinished.
Because worker threads hold disjoint contiguous column slices of each head, threads never contend on shared state writes.
When host updates are fewer than threads, \sys splits one update across independent row columns.
Prior systems explore parts of this design: APEX mixes GPU and host requests in one batch~\citep{apex2025}.
JetFire waits for short approximate CPU attention~\citep{jetfire2026}.
KTransformers embeds CPU handovers inside a CUDA graph~\citep{ktransformers2025}.
In contrast, \sys executes exact, ordered updates over changing states with equal bits across tiers.
Calling the same compiled CPU code via CUDA host functions stretches steps by 1.09$\times$ on SDM-1.4B and 1.04$\times$ on SDM-7B.

Continuous batching changes active requests, yet CUDA graphs fix tensor addresses.
\sys bridges both with owned, graph-stable slots.
Each request holds one fixed-address slot on its tier for its lifetime.
Small GPU indirection tables map dense batch positions to slot identifiers.
Arrivals and completions update table entries without recapturing graphs.
Every host message carries its slot identifier so both processors address the same state.

\subsection{Batch Composition}\label{sec:design_batch}

With CPU updates on an RTX 4090, placement changes per-request decode cost only slightly at moderate host counts.
One GPU request adds 0.05 ms on SDM-1.4B, and one host request adds 0.06 ms.
On SDM-7B, they add 0.23 ms and 0.22 ms.
Total batch size therefore dominates throughput, keeping policy simple.
At larger host counts, CPU bandwidth grows more visible, as shown in Section~\ref{sec:evaluation}.

Because every token touches fixed row counts, step time tracks Equation~\ref{eq:step}.
At load time, \sys times roughly a dozen batches to estimate $F$, $a$, $s$, and $c$.
It admits another host request only when Equation~\ref{eq:pay} holds beyond prediction error, up to latency and host-memory limits.
Concurrent prompts stretch online token intervals past isolated steps.
\sys therefore scales target budgets by the empirical ratio of finished request durations to predicted step times.
Load-time profiling also times two batches and picks them when faster than one batch.

\begin{algorithm}[t]
\caption{Per-step request scheduling in \sys.}
\label{alg:scheduler}
\small
\begin{algorithmic}[1]
\State Ingest newly arrived requests into $Q_{\mathrm{wait}}$
\State Finalize any completed state transfers
\State Update $h_{\mathrm{lim}}$ from latency ratio and Equation~\ref{eq:step}
\While{free GPU slot exists and $Q_{\mathrm{wait}} \neq \emptyset$}
  \State Start head of $Q_{\mathrm{wait}}$ on a free GPU slot
\EndWhile
\If{no host start active and $|\mathcal{H}| + h_{\mathrm{pend}} < h_{\mathrm{lim}}$}
  \If{free host slot exists and $Q_{\mathrm{wait}} \neq \emptyset$}
    \State Begin layer-by-layer host start for head of $Q_{\mathrm{wait}}$
  \EndIf
\EndIf
\State Run one decode step over GPU requests $\mathcal{G}$ and host requests $\mathcal{H}$
\For{each finished request $r$}
  \State Release $r$'s slot and record its duration ratio
\EndFor
\end{algorithmic}
\end{algorithm}

Algorithm~\ref{alg:scheduler} runs before every decode step.
It ingests arrivals, finalizes completed transfers, and refreshes host limit $h_{\mathrm{lim}}$ from recent request completions.
New requests always claim free GPU slots first so GPU memory remains full before host memory is used.
Once GPU slots fill, at most one waiting request starts in host memory at a time so concurrent starts do not contend for layer buffers.
After the step finishes, completed requests release their slots and update the duration ratio.
Each finished request compares its elapsed decoding time against the predicted sum of its steps.
The server takes the ratio below which 90\% of the latest 200 finished requests fall.
That single feedback factor absorbs prompt interruptions and state-copy contention without hand-tuned server constants.

Every request stays on its starting tier until completion.
Moving a host request to a free GPU slot copies its entire state across the link.
At 25 GB/s, that copy takes 64 ms for SDM-1.4B's 1.6 GB state and 172 ms for SDM-7B's 4.3 GB state.
Moving removes at most the per-host-request cost of 0.06 ms or 0.22 ms per token.
Even with zero marginal GPU cost, migration needs over 1,000 tokens for SDM-1.4B and nearly 800 for SDM-7B to pay back its transfer time.
This calculation omits the freed host slot, whereas the measured evaluation includes it.
\sys therefore disables migration by default, while supporting it on request.
Enabling migration gave 1.03$\times$ on SDM-1.4B and 0.82$\times$ on SDM-7B, reported in Section~\ref{sec:evaluation}.

Operators select one of two placement policies at server startup.
GPU first fills GPU memory with whole states and places excess requests in host memory for maximum throughput.
Host only places every state in host memory, leaving GPU memory to weights and buffers.
For SDM-1.4B on 24 GB, GPU first reaches 2.2$\times$ throughput in 21.3 GiB, while host only reaches 1.6$\times$ in 3.0 GiB.

\begin{figure}[t]
\centering
\includegraphics[width=\columnwidth]{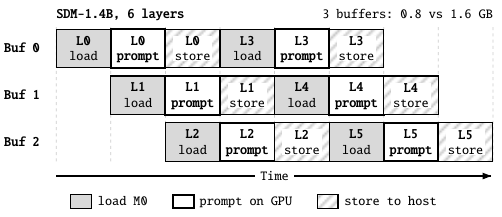}
\caption{Three single-layer GPU buffers stream a prompt's initial and final states without reserving a full GPU slot.}
\label{fig:layerwise_start}
\end{figure}

\subsection{Starting in Host Memory}\label{sec:design_start}

The GPU reads prompts far faster than the CPU could decode them token by token.
Yet a full GPU has no free slot for a host request's entire state.
A layer's state is final once that layer finishes reading the prompt.
Figure~\ref{fig:layerwise_start} therefore cycles three single-layer GPU buffers across memory layers.
One buffer loads the next layer's initial state $M_0$ while a second serves the active layer.
A third buffer drains the previous layer's final state back to host memory.
Three buffers take 0.8 GB instead of 1.6 GB for SDM-1.4B, and 1.6 GB instead of 4.3 GB for SDM-7B.
LayerKV~\citep{layerkv2024} and FlashOffloading~\citep{flashoffloading2026} similarly stream append-only KV caches through layer buffers.
Sparse recurrent states additionally load a nonzero initial state and mutate rows until the prompt ends.

Starts and decoding share the host-GPU link.
Whenever a prompt waits for a layer state, active requests decode a token instead of stalling.
Because CPU updates leave the link largely idle during decoding, prompt state transfers face little contention.
During a new-state transfer on SDM-1.4B, decode steps stretch to 1.12$\times$ under \sys, versus 1.78$\times$ when decoding copies rows over the same link.
On SDM-7B across 880 RTX 4090 starts with 512-token prompts, median time to first token is 0.24 s in host memory.
A GPU start under queueing reaches its first token in 0.17 s instead.
Active SDM-7B decode steps stretch by 4.5 ms while a prompt executes on the GPU.
They stretch by 1.1 ms while initial and final layer states transfer simultaneously in both directions.
Draining a finished layer state back to host memory adds only 0.1 ms per step.
The three-stage buffer ring decouples loading, prompt execution, and writeback so decoding overlaps transfers with minimal link stalls.

\section{Generating the CPU Update}\label{sec:compiler}

In \sys, the GPU reads a request's prompt and the CPU continues decoding from the resulting state.
If the CPU computes slightly different floating-point values, those differences persist in the state for all later tokens and change outputs.
Request placement would then alter model behavior.
Operation order determines exact bits, and that order exists only inside the compiled GPU kernel.
For SDM, writing a plain loop from source alters 45 outputs per million in BF16 and 84\% in FP32.
Other Triton launch settings alter 7 to 39 outputs per million in BF16 and 53 to 70\% in FP32.
Such rounding shifts quickly alter generated text.
On trained RAM-Net-340M with 64-token prompts, reversing only the sum order of each token's eight rows diverges logits on all 55 prompts within 29 tokens.
Within 256 tokens, 13 of 33 greedy outputs change from token 6, and all 22 sampled outputs change from token 19 under fixed seeds.
A same-order control matches all 11 prompts.
Outputs shift rather than degrade quality, yet placement transparency breaks.
\sys therefore preserves placement invariance per fixed batch size across tested models, not across batch sizes.
Our compiler takes the compiled GPU kernel and a short state description covering heads, rows, and row size.
Every model runs unchanged, except RAM-Net, whose fused kernel executes its original statements as two kernels with identical bits.

\subsection{Tracing the Kernel}\label{sec:compiler_trace}

The compiler intercepts the compiled PTX kernel at a small launch and executes all lanes symbolically.
Data inputs such as row indices, weights, values, and state rows become symbolic values.
Lane identifiers, dimensions, and in-block offsets remain concrete integers.
This pass emits a per-stream expression graph capturing exact operation order, fused multiply-adds, and rounding points for every written row and output.
Symbolic tracing succeeds because sparse state kernels have no data-dependent loop lengths.
When one update spans consecutive launches, such as NSD's update and read kernels, the tracer joins them into one graph.
Prior systems such as Ocelot~\citep{ocelot2009} and Polygeist~\citep{polygeist2021} translate whole GPU programs onto CPUs, whereas tracing here recovers one update's dependency graph to split it.
Across 24 compiled SDM builds tested offline against PTX, the tracer handles every configuration, including a Triton 3.5.1 build that reverses multiply-add fusion order across rows 0--15 versus 16--63.
It also tracks packed 16-bit BF16 halves, index shuffles, and matrix tile transfers, and models NSD's conditional write gate and 16-row FP32 pages.

\begin{figure}[t]
\centering
\includegraphics[width=\columnwidth]{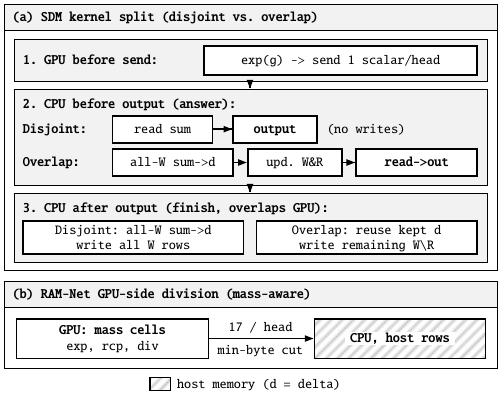}
\caption{Compiler split of one kernel: GPU-only work, CPU output path (disjoint vs.\ overlap), and deferred writes.}
\label{fig:compiler_split}
\end{figure}

\subsection{Dividing the Update}\label{sec:compiler_divide}

Figure~\ref{fig:compiler_split} illustrates how backward program slicing~\citep{weiser1984} divides each update into three parts.
Walking backward from the output node finds every operation that the next layer waits for.
For SDM, the output computes a weighted sum of the read rows.
Whether a token also changes one of those read rows is known only at runtime.
Generated CPU code therefore compares read and write row indices for every token.
When the two sets are disjoint under our default cut schedule, the output reads untouched rows directly and defers both write preparation and all row writes.
When any index overlaps, the write residual depends on all write rows, so the CPU first computes and caches the shared write delta across all write rows.
It then updates overlapping rows, computes the output, and defers only non-overlapping row writebacks, reusing the cached delta.
An optional uncut fallback always prepares the shared delta before replying and skips preparation during deferred writebacks.
On one CPU core, slicing cuts pre-answer work from 32.2 to 17.2 $\mu$s per head in our hand-written baseline, and from 33.3 to 18.2 $\mu$s in generated BF16 code.

Consider one column of a single SDM row flowing through the three parts.
For write rows $W$, read rows $R$, decay factor $d$, weights $w$ and $q$, rate $\beta$, and input $v$, each column computes
\begin{align*}
u &= \textstyle\sum_{i \in W} (d \cdot w_i)\, s_i, & \delta &= (v - u)\,\beta, \\
s_i &\leftarrow d\,s_i + w_i\,\delta \;\; (i \in W), & o &= \textstyle\sum_{j \in R} q_j\,s_j.
\end{align*}
First, the GPU computes the exponential decay factor $d$ before sending the compact message.
Next, when $W$ and $R$ are disjoint, the CPU computes $o$ from untouched rows in $R$ and defers $u$, $\delta$, and all writes in $W$.
When $W$ and $R$ overlap, $\delta$ requires summing over every row in $W$, including write-only rows in $W \setminus R$.
The CPU therefore computes and caches $u$ and $\delta$ across all $W$, updates overlapping rows $i \in W \cap R$, and computes $o$.
After replying, it reuses cached $\delta$ to write back only remaining rows $i \in W \setminus R$.
Every scalar operation keeps the exact order recovered from PTX, so slicing changes scheduling without altering any bit.

Approximate GPU instructions such as exponential, reciprocal, and floating-point division have no CPU instruction yielding identical bits.
Software emulation can reproduce them~\citep{sfusim2026}, yet native CPU instructions cannot.
The compiler pins approximate operations and any state cells they read to the GPU.
It then solves a minimum-byte graph cut to minimize data crossing the link.
For SDM, only one decay scalar crosses per head.
For RAM-Net, the approximate division depends on each row's mass scalar, which is one cell per row.
The compiler keeps those mass cells in GPU memory, updates them on the GPU, and sends 17 numbers per head across the cut.
Keeping one state cell on the GPU creates a lifetime hazard across slot reuse.
In an earlier revision, a reset executed through a GPU-only batch left stale masses in a host slot for the next request.
All batch shapes now share a single live-slot mask that refreshes mass cells across resets, transfers, and GPU-only steps.

\subsection{Fast Code with Equal Bits}\label{sec:compiler_tune}

Table~\ref{tab:compiler_models} summarizes the three compiled models.
The dependency graph specifies which loop transformations leave every scalar bit unchanged.
The compiler may alter column chunk size, rows summed at once, prefetch timing, output slicing, and loop fusion.
It never reorders the operations leading to any single scalar result.
From those choices, the generator emits C++ kernels using AVX2 and fused multiply-add (FMA) instructions.
On one core, the generated code matches our hand-written SDM implementation.

\begin{table}[t]
\caption{Compiled kernels and offline codegen time. PTX/Expr lists PTX instructions and expression nodes.}
\label{tab:compiler_models}
\centering
\scriptsize
\setlength{\tabcolsep}{2.2pt}
\begin{tabular}{@{}l l l l r r c@{}}
\toprule
\textbf{Model} & \textbf{Kernels} & \textbf{GPU ops} & \textbf{Cut/head} & \textbf{PTX/Expr} & \textbf{Gen (ms)} & \textbf{Bits} \\
\midrule
SDM & 1 Triton & exp & 1 scalar & 649/936 & 699 & Yes \\
NSD & 2 Triton & none & 0 & 387/567 & 398 & Yes \\
RAM-Net (base) & 1 CUDA & exp, rcp & 8 scalars & 708/190 & 485 & Yes \\
RAM-Net (mass) & 1 CUDA & exp, rcp, div & 17 + 1/row & -- & -- & Yes \\
\bottomrule
\end{tabular}
\end{table}

Table~\ref{tab:compiler_models} lists median offline PTX-to-C++ codegen times on one EPYC 7C13 core: 699 ms for SDM, 398 ms for NSD, and 485 ms for non-mass-weighted RAM-Net-1.3B.
These cover tracing and header emission for 8, 6, and 3 recorded variants, excluding PTX compilation, search, build, and calibration; mass-weighted RAM-Net was not timed separately.

Because optimal loop shape depends on the host CPU and batch size, \sys searches the safe space automatically.
Starting from the default loop, coordinate search varies one property at a time across chunk sizes, row groups, prefetch modes, and loop fusion.
It halts immediately if any two variants disagree on a single bit.
It keeps up to six nondominated variants in one compiled binary, because small host batches favor different chunking and prefetching than large batches.
At load time, calibration times those variants and selects the fastest combination of variant and column split for each batch size.
Changing variants reads a small table rather than recapturing CUDA graphs.
Across 240 bit-identical SDM, 96 NSD, and 14 RAM-Net variants, omitting output slicing slows answers 1.74$\times$ to 2.19$\times$ when read and write rows are disjoint.
Loop shape adds 25\% to 36\% on one thread for SDM, reaching 0.64$\times$ in BF16 and 0.75$\times$ in FP32, and 5\% to 9\% for NSD and RAM-Net.
Four-thread memory contention narrows those gains, so load-time calibration keeps the default loop unless another variant wins by over 3\%.

Before any generated kernel serves requests, \sys compares all variants against the real GPU kernel on random inputs, bit for bit.
This runtime check tests exactness rather than proving it formally, because the GPU driver compiles PTX further into machine code.
The compiler refuses kernels with unrecognized instructions, data-dependent addresses, or unsupported layouts.
It also refuses dense linear attention models such as GLA~\citep{gla2023}, where every token modifies the entire state and a CPU would scan every row per token.

\section{Implementation}\label{sec:implementation}

\sys is a PyTorch library backed by a C++ and CUDA runtime totaling 7,823 lines of code.
About 3,240 Python lines implement the state planner, schedule controller, continuous-batching server, and transfer wrapper.
About 1,930 Python lines implement the PTX symbolic tracer, split C++ code generator, and coordinate-search tuner.
About 1,770 C++ and CUDA lines implement the mapped-flag handover, pinned thread pool, single-instruction multiple-data (SIMD) update runtime, and row-transfer kernels.
Model integrations stay small and leave upstream packages unedited.
The SDM frontend uses 200 lines, NSD uses 182 lines, RAM-Net uses 228 lines, and the dense GLA and Mixture-of-Memories (MoM) adapter takes 270 lines~\citep{mom2026}.
Adding a model requires describing its layer state geometry, providing its initial state tensor, and wrapping its state-kernel launch.

Each request owns a fixed-address slot on its assigned tier for its entire lifetime.
Small GPU indirection tables map dense batch positions to slot identifiers so captured CUDA graphs stay valid across arrivals and completions.
\sys captures one CUDA graph per active batch size and pads intermediate sizes with an empty slot.
Host state banks are allocated on huge pages on the non-uniform memory access (NUMA) node nearest the GPU.
CPU worker threads are pinned across cores to spread last-level cache pressure.
The generated CPU kernels compile with AVX2 and fused multiply-add instructions, disabling automatic floating-point contraction so operation order matches PTX.
Our implementation currently targets x86-64 hosts, a single GPU, and models with at least two memory layers.

Verification runs offline and at load.
An independent lane-by-lane PTX reference checks generated code without a GPU, catching five planted faults: missing tiny-value flushes, stale masses, unstored masses, unguarded write gates, and omitted overlap checks.
Seven additional tests cover the shared RAM-Net live-slot mask across resets and transfers, before load-time bit checks run on the GPU.
Host banks pre-allocate huge-page slabs and pinned per-layer message rings to avoid page faults during steady decoding.

\section{Evaluation}\label{sec:evaluation}

Our evaluation answers five questions.
We measure how much steady decoding throughput and serving goodput host memory unlocks, and what the CPU update adds.
We also test whether compiled CPU code stays exact and fast across models, and where offloading stops paying.

\subsection{Setup}\label{sec:eval_setup}

Table~\ref{tab:setup} lists both evaluation machines and all four sparse linear attention models.
The 24 GB RTX 4090 host uses one 64-core AMD EPYC 7C13 with 128 logical CPUs and 251.5 GiB usable Linux memory and supplies our main results.
The 96 GB H20 evaluates high-capacity GPUs where many states fit.
Unless varied, CPU updates use up to 32 pinned threads.
Both GPUs run SDM-1.4B and SDM-7B with random weights because no trained checkpoints are public; SDM fixes row counts per token regardless of weights.
NSD-1.3B runs with random weights and the 32\% open write-gate rate reported in its paper, while RAM-Net-1.3B runs with released trained weights.
Because 100 RAM-Net-1.3B states fit on the RTX 4090, we cap its GPU state budget from 4 to 64 states to test memory-constrained regimes.
Before any model is timed, logits and final states must match the model's own GPU kernel bit for bit on the same batch.
Where states exceed GPU memory, a slow reference run streams selected layers from host memory.

\begin{table*}[t]
\caption{Evaluation hardware and models. SDM and NSD use random weights; RAM-Net uses released trained weights.}
\label{tab:setup}
\centering
\small
\setlength{\tabcolsep}{5.5pt}
\begin{tabular}{@{}l r r r r l@{}}
\toprule
\textbf{Model} & \textbf{State (GB)} & \textbf{Used (MB)} & \textbf{Fit on 24 GB} & \textbf{Fit on 96 GB} & \textbf{Weights} \\
\midrule
SDM-1.4B & 1.60 & 3.1 & 13 & 60 & Random \\
SDM-7B & 4.30 & 8.4 & 2 & 20 & Random \\
NSD-1.3B & 3.20 & $\le$1.6 & 6 & -- & Random \\
RAM-Net-1.3B & 0.22 & 3.5 & 100 & -- & Trained \\
\midrule
\textbf{Hardware} & \textbf{GPU (GB)} & \textbf{Host CPU, RAM (GiB)} & \textbf{Threads} & \textbf{Link (GB/s)} & \textbf{CPU row (GB/s)} \\
\midrule
RTX 4090 & 24 & EPYC 7C13, 251.5 & 32 & 25 & 67 \\
H20 & 96 & Xeon 8457C, 409.0 & 32 & 34 & 94 \\
\bottomrule
\end{tabular}
\end{table*}

We separate the contribution of offloading from our specific update mechanism.
Full GPU is the existing baseline, keeping all states in GPU memory and queueing excess requests.
Swapping whole states moves complete request states between GPU and host memory on turns.
For NSD, we also compare against its native design of reading and updating host pages over PCIe~\citep{nsd2026}.
Our two offloading alternatives run inside the same runtime with the same model kernels.
Copying rows, modeled after SparseServe~\citep{sparseserve2025}, fetches all rows before GPU compute.
Two batches overlap CPU updates behind a second GPU batch.
Because host requests require small transfer buffers, steady decoding reserves one fewer GPU slot on SDM-1.4B than full GPU, running 12 GPU requests rather than 13.
In online serving, the three single-layer prompt buffers occupy one additional GPU state slot, yielding 11 GPU slots on SDM-1.4B and 1 on SDM-7B.
Copying rows could be further tuned by fetching read rows ahead of write rows, which we leave outside this study.

\subsection{Decoding Throughput}\label{sec:eval_decode}

\begin{figure*}[t]
\centering
\includegraphics[width=\textwidth]{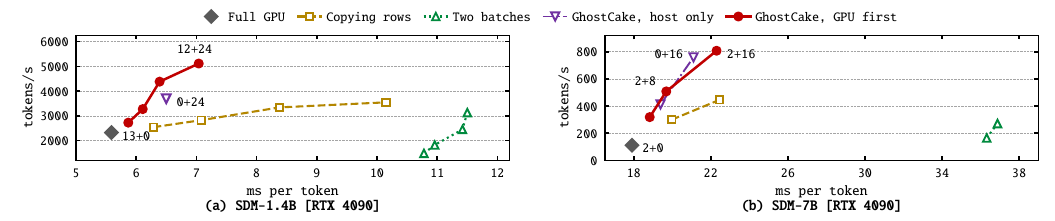}
\caption{Steady decoding throughput versus time per token on the RTX 4090 using non-shared real states.}
\label{fig:decode}
\end{figure*}

Figure~\ref{fig:decode} plots steady decoding throughput against time per token on the RTX 4090, using non-shared real states.
For SDM-1.4B, full GPU decodes 13 requests in 5.59 ms per token, reaching 2,326 tokens/s.
Adding 24 host requests raises \sys throughput to 2.20$\times$ full GPU at 7.04 ms per token, a 26\% latency increase.
On SDM-1.4B, copying rows reaches 1.53$\times$ at 10.15 ms, capturing less than half of the net gain, while two batches reach 1.34$\times$ at 11.50 ms.
In-place CPU updates contribute over half of SDM-1.4B's net throughput jump to 2.20$\times$.
At matched 7.1 ms latency, copying rows supports only 8 host requests for 1.22$\times$, whereas \sys reaches 2.20$\times$.
For SDM-7B, full GPU fits 2 requests in 17.91 ms, and adding 8 host requests lifts \sys to 4.55$\times$ at 19.69 ms, only 10\% longer.
On SDM-7B, where steps are longer, offloading via copying rows already captures most of the jump at 4.00$\times$ and 22.45 ms, while two batches reach 2.43$\times$ at 36.88 ms.

\sys can also place every state in host memory.
On the 24 GB GPU, host-only SDM-1.4B with 24 requests reaches 1.59$\times$ full GPU at 6.50 ms while using 3.0 GiB of GPU memory instead of 22.2 GiB for full GPU.
Host-only SDM-7B with 8 requests reaches 3.70$\times$ at 19.39 ms in 13.4 GiB instead of 21.0 GiB.
With more host memory, throughput climbs further on real states.
SDM-7B with 2 GPU and 16 host requests hits 7.22$\times$ at 22.33 ms, versus 5.72$\times$ for copying rows.
SDM-1.4B with 12+48 hits 3.03$\times$ at 8.52 ms, versus 1.70$\times$ for copying rows.
Host-only SDM-7B with 16 requests hits 6.79$\times$ at 21.10 ms in 14.0 GiB.
Larger states amplify gains at fixed per-token bytes.
With 6 host requests on SDM-1.4B, growing states from 0.75 to 12 GiB raises \sys from 1.14$\times$ to 5.63$\times$, versus 1.03$\times$ to 5.05$\times$ for copying, plotted in Figure~\ref{fig:when_pays}b.
On SDM-7B with 4 host requests across 4, 8, and 16 GiB states, where zero states fit on 24 GB, step time stays flat at 18.83, 19.05, and 18.85 ms.
At matched batch sizes, all-host execution adds 1.07$\times$ on 12 SDM-1.4B requests and 1.03$\times$ on 8 SDM-7B requests at 1 GiB over GPU-only steps.
For 36 SDM-1.4B requests at 0.375 GiB, all-host execution adds 1.152$\times$ over GPU-only steps.
Every host request adds host memory and latency, so host capacity or latency targets set the upper bound.

On NSD-1.3B, 6 states fit on the RTX 4090 at 11.21 ms per token.
With 5 GPU and 12 host requests at 32\% open write gates, \sys reaches 2.47$\times$ at 12.89 ms.
Within the same runtime, NSD's native link-access mode reaches 2.21$\times$ at 14.37 ms, copying pages reaches 2.40$\times$ at 13.22 ms, and two batches reach 1.31$\times$ at 24.19 ms.
Running all 17 requests on the GPU while sharing 4 real states, a proxy for larger GPU memory, hits 2.51$\times$ at 12.68 ms, only 1.7\% faster than \sys.
With all write gates open across 5 GPU and 8 host requests, \sys leads native link access by 1.21$\times$ and copying by 1.03$\times$.
Because NSD uses large 8 KiB pages, PCIe bandwidth already nears peak, leaving smaller gains for CPU updates over copying.

\subsection{Serving Goodput}\label{sec:eval_serving}

\begin{figure*}[t]
\centering
\includegraphics[width=\textwidth]{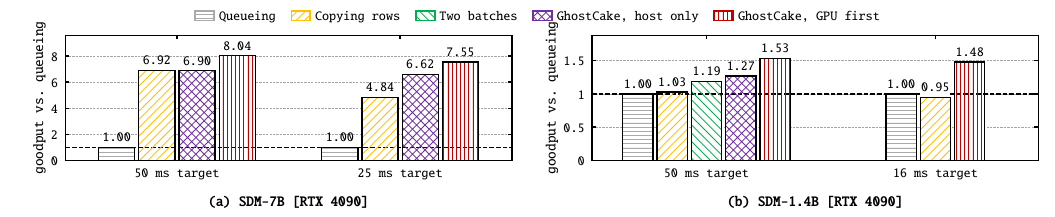}
\caption{RTX 4090 serving goodput vs.\ queueing with migration disabled. At 16 ms on SDM-1.4B, copying uses its better 12+12 cap.}
\label{fig:serving}
\end{figure*}

We define goodput once as the arrival rate at which 90\% of requests get their first token within 1 s and later tokens within the target on average.
Each stream excludes its first 5\% of arrivals as warmup, and shed requests count as misses.
Goodput is linearly interpolated at 90\% attainment between adjacent passing and failing measured loads, distinct from discrete measured runs used for latencies and counters.
All serving runs disable migration, verified at zero moves across 128 RTX 4090 runs; non-migrating queueing and host-only baselines reuse matched runs.
Synthetic workloads use random arrivals with 512-token prompts and 256-token outputs on average.
Figure~\ref{fig:serving} reports RTX 4090 goodput.
On SDM-7B across four 500-request streams per load, we pool success counts across streams before interpolating, yielding 0.156 requests/s for queueing.
At a 50 ms token target, \sys serves 8.04$\times$ queueing goodput, while copying rows serves 6.92$\times$ and host-only \sys serves 6.90$\times$.
At a tighter 25 ms target, \sys sustains 7.55$\times$, beating copying rows at 4.84$\times$ by a 1.56$\times$ goodput ratio.
Serving gains exceed steady decoding's 4.55$\times$ because two GPU slots must stay mostly idle under queueing to satisfy the 1 s first-token bound.
Those two slots sit busy only 36\% of the time at peak queueing load, whereas nine mixed slots run busy 74\% of the time.

\begin{table}[t]
\caption{RTX 4090 serving goodput (no migration). SDM-7B pools four streams; SDM-1.4B interpolates two streams separately.}
\label{tab:4090_serving}
\centering
\footnotesize
\setlength{\tabcolsep}{2.4pt}
\begin{tabular}{@{}l l r r@{}}
\toprule
\textbf{Model, target} & \textbf{Policy, slots} & \textbf{Rate (req/s)} & \textbf{vs.\ Queue} \\
\midrule
SDM-7B, 50 ms & Queue 2+0 & 0.156 & 1.00$\times$ \\
SDM-7B, 50 ms & Copy 1+8 & 1.081 & 6.92$\times$ \\
SDM-7B, 50 ms & \sys 1+8 & 1.256 & 8.04$\times$ \\
SDM-7B, 50 ms & Host 0+8 & 1.077 & 6.90$\times$ \\
SDM-7B, 25 ms & Copy 1+8 & 0.753 & 4.84$\times$ \\
SDM-7B, 25 ms & \sys 1+8 & 1.176 & 7.55$\times$ \\
SDM-7B, 25 ms & Host 0+8 & 1.031 & 6.62$\times$ \\
\midrule
SDM-1.4B, 50 ms & Queue 13+0 & 6.758, 7.310 & 1.00$\times$ \\
SDM-1.4B, 50 ms & Copy 11+24 & 7.060, 7.388 & 1.03$\times$ \\
SDM-1.4B, 50 ms & \sys 11+24 & 10.269, 11.236 & 1.53$\times$ \\
SDM-1.4B, 16 ms & Copy 12+12 & 6.757, 7.260 & 0.95$\times$ \\
SDM-1.4B, 16 ms & Copy 11+24 & 4.979, 6.203 & 0.76$\times$ \\
SDM-1.4B, 16 ms & \sys 11+24 & 10.017, 11.749 & 1.48$\times$ \\
\bottomrule
\end{tabular}
\end{table}

On SDM-1.4B across two 1,000-request streams, we interpolate each stream separately and average per-stream ratios against queueing.
Queueing serves 6.758 and 7.310 requests/s at 50 ms, and 7.10 and 7.58 at 16 ms.
Table~\ref{tab:4090_serving} summarizes RTX 4090 serving points across both models and targets.
\sys reaches 1.53$\times$ at 50 ms, beating copying's 1.03$\times$ by 1.49$\times$ and two batches' 1.19$\times$ by 1.29$\times$, and reaches 1.48$\times$ at 16 ms.
In contrast, copying rows falls to 0.95$\times$ at 16 ms with 12 GPU and 12 host slots, and to 0.76$\times$ with 11 GPU and 24 host slots.
At tighter 12 and 10 ms targets, automatic host-count selection reaches 1.26$\times$ and 1.06$\times$ over queueing.
Copying rows suffers in serving because whole-state transfers of new host requests share PCIe with per-step row fetches.
At equal batch sizes, an active SDM-1.4B decode step stretches to 1.78$\times$ during a new-state transfer under copying, versus 1.12$\times$ under \sys.
Host-only \sys achieves 1.27$\times$ in 3.7 GiB of GPU memory instead of 22.3 GiB, or 1.39$\times$ with 36 host requests in 3.9 GiB.
Increasing SDM-1.4B's host limit from 24 to 48 lifts goodput only from 1.53$\times$ to 1.57$\times$ because prompts consume 30\% of GPU time.

We also evaluate SDM-7B on the public Microsoft Azure LLM Inference Trace 2023 under CC BY 4.0 with prompts up to 4,096 tokens, pooling runs across streams before interpolating.
At 50 ms, queueing serves 0.169 requests/s; \sys serves 1.141 requests/s, or 6.75$\times$, with 1+8 slots and 1.617 requests/s, or 9.57$\times$, with 1+16, versus copying's 1.006 and 1.257.
At 25 ms, queueing serves 0.157 requests/s; \sys 1+8 reaches 0.493 versus copying's 0.420 requests/s, a narrower 1.17$\times$ ratio because long prompts dominate step pauses.
With 1+16 slots at 25 ms, \sys holds 0.492 requests/s versus copying's 0.385, a 1.28$\times$ ratio.

In our earlier row-copying loop, SDM-1.4B served 0.88$\times$ of queueing, while swapping whole states reached 0.92$\times$ on SDM-1.4B and 0.57$\times$ on SDM-7B.
Enabling migration yielded 1.03$\times$ on SDM-1.4B at 12 ms and regressed SDM-7B to 0.82$\times$ at 22 ms, motivating our no-migration default.
In measured SDM-7B 1+8 runs at 1.15 requests/s across 2,000 requests with zero moves, 129 requests are shed and 1,871 complete.
Completed requests record first-token latencies of 247.7, 660.0, and 978.2 ms at p50, p95, and p99, and mean later-token latencies of 21.0, 23.7, and 26.6 ms.

Table~\ref{tab:h20_serving} reports migration-disabled 50 ms H20 goodput, interpolating two streams separately and averaging per-stream ratios against each stream's better queueing baseline.
On SDM-7B, GPU-$M_0$ queueing with 18 slots is 1.00$\times$ over plain queueing at 0.98$\times$ with 19 slots.
\sys reaches 1.42$\times$, beating copying at 0.99$\times$ by 1.43$\times$ and two batches at 1.18$\times$ by 1.20$\times$, with host only at 1.33$\times$ in 21.4 GiB.
On SDM-1.4B, plain queueing with 59 slots is 1.00$\times$ over GPU-$M_0$ queueing at 0.96$\times$, and \sys reaches 1.01$\times$ because prompts dominate GPU time.
Across nine highest-passing measured H20 loads with move counters, all record zero moves, without extrapolating to all 45 loads.
At those measured loads, median later-token latency rises from 15.1--15.4 ms to 32.7--38.1 ms on SDM-7B, and from 12.3--12.5 ms to 35.4--37.8 ms on SDM-1.4B.

\begin{table}[t]
\caption{H20 50 ms serving (no migration), per-stream average vs.\ better queueing. Prompt: ms/start; Step: ms/step.}
\label{tab:h20_serving}
\centering
\scriptsize
\setlength{\tabcolsep}{2.2pt}
\begin{tabular}{@{}l r r r r@{}}
\toprule
\textbf{Model, policy} & \textbf{GPU (GiB)} & \textbf{Goodput} & \textbf{Prompt (ms)} & \textbf{Step (ms)} \\
\midrule
SDM-7B, queueing & 90.6 & 0.98$\times$ & -- & -- \\
SDM-7B, queue ($M_0$ GPU) & 90.6 & 1.00$\times$ & 73.6 & 10.82 \\
SDM-7B, copying & 91.2 & 0.99$\times$ & 61.1 & 19.50 \\
SDM-7B, two batches & 90.7 & 1.18$\times$ & -- & -- \\
SDM-7B, \sys & 90.7 & 1.42$\times$ & 59.5 & 20.83 \\
SDM-7B, host only & 21.4 & 1.33$\times$ & 49.3 & 17.28 \\
\midrule
SDM-1.4B, queueing & 93.0 & 1.00$\times$ & 27.0 & 5.61 \\
SDM-1.4B, \sys & 92.8 & 1.01$\times$ & 30.3 & 15.54 \\
\bottomrule
\end{tabular}
\end{table}

\subsection{Mechanism and Compiler Ablation}\label{sec:eval_ablation}

\begin{figure*}[t]
\centering
\includegraphics[width=\textwidth]{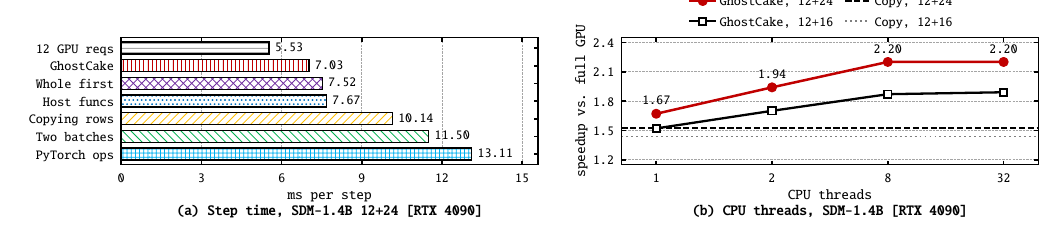}
\caption{Step-time ablation and CPU thread scaling for SDM-1.4B on the RTX 4090.}
\label{fig:ablation}
\end{figure*}

Figure~\ref{fig:ablation}a breaks down the 12+24 SDM-1.4B step on the RTX 4090.
Starting from copying rows at 10.14 ms, moving the update to the CPU in one batch with CUDA host functions cuts step time to 7.67 ms, a 1.32$\times$ drop.
Replacing host functions with mapped-flag handover inside a CUDA graph cuts it to 7.52 ms when running the whole update before replying.
Ordering output dependencies ahead of deferred writes reaches 7.03 ms.
On SDM-7B at 2+8 requests, step time drops from 22.43 ms for copying to 20.46 ms with host functions, 19.90 ms unsliced with mapped flags, and 19.66 ms with \sys.
Two batches take 11.50 ms on SDM-1.4B and 36.86 ms on SDM-7B, making one batch 1.64$\times$ and 1.87$\times$ faster.

Across primary single-batch SDM runs on both GPUs, up to 24 host requests on RTX 4090 and 128 on H20, CPU updates beat copying by 1.06$\times$ to 1.44$\times$.
At larger RTX 4090 host batches, the advantage widens further to 1.26$\times$ on SDM-7B at 2+16 and 1.78$\times$ on SDM-1.4B at 12+48.
With 32 CPU threads, output-first ordering contributes 1.06$\times$ on SDM-1.4B and 1.01$\times$ on SDM-7B because the GPU hides part of the wait.
When CPU threads are scarcer, ordering matters more: at one thread, SDM-1.4B gains 1.28$\times$ from slicing.
Meanwhile, writing SDM's update using standard PyTorch CPU operators takes 13.11 ms on SDM-1.4B and 23.21 ms on SDM-7B.
That is 1.86$\times$ and 1.18$\times$ slower than \sys, and 1.29$\times$ and 1.03$\times$ slower than copying rows.
Compiled custom loops are therefore essential for CPU updates to beat row fetching.

Generated CPU code matches our hand-written SDM update and passes bit-exact GPU checks on SDM, NSD, and RAM-Net.
Across 18 compiled SDM builds spanning BF16 and FP32, 8 to 32 columns, and 1 to 4 warps, generated code matches GPU bits in all 18.
Hand-written upstream code matches 2 of 18, and PyTorch operators match 0 of 18.
On one core in BF16, generated code takes 44.6 $\mu$s per head with 18.2 $\mu$s before output, versus 47.4 $\mu$s hand-written with 35.1 $\mu$s before output.
PyTorch operators take 105.8 $\mu$s in BF16 and 387.8 $\mu$s in FP32.
The compiler refuses dense linear attention such as GLA because every token modifies the full state.

Figure~\ref{fig:ablation}b shows CPU thread scaling for SDM-1.4B on the RTX 4090: \sys keeps 2.20$\times$ at 8 threads, 1.94$\times$ at 2, and 1.67$\times$ at 1, beating copying's 1.53$\times$ everywhere.
Recorded load-time calibration runs finish in 1.9 s for SDM-1.4B, 5.1 s for SDM-7B, 4.3 s for NSD-1.3B, and 2.5 s for RAM-Net-1.3B.

\subsection{When Offloading Pays and Limits}\label{sec:eval_limits}

\begin{figure*}[t]
\centering
\includegraphics[width=\textwidth]{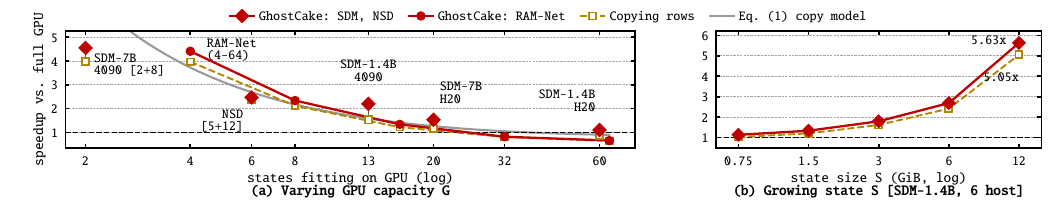}
\caption{When offloading pays on non-shared states: (a) speedup vs.\ GPU capacity $G$ with Eq.~\ref{eq:step} copy model; (b) growing state size $S$.}
\label{fig:when_pays}
\end{figure*}

Figure~\ref{fig:when_pays}a plots speedup vs.\ GPU state capacity $G$ across all models and both GPUs.
Figure~\ref{fig:when_pays}b shows SDM-1.4B gains rising as state size $S$ grows at fixed per-token bytes.
Gain declines steadily with $G$ across non-shared states, confirming Section~\ref{sec:bg_cost}.
On the 96 GB H20, SDM-7B fits 20 states and gains 1.53$\times$ at 18+32 with 63\% longer steps, versus copying's 1.17$\times$.
SDM-1.4B fits 60 states on H20 and gains 1.10$\times$ at 59+32 with 38\% longer steps, whereas copying loses at 0.88$\times$.
RAM-Net-1.3B hits 4.41$\times$, 2.34$\times$, and 1.34$\times$ at 4, 8, and 16 GPU states, beating copying by 1.01$\times$ to 1.11$\times$.
At 32 and 64 states, RAM-Net loses at 0.82$\times$ and 0.66$\times$ from 32-head per-layer cost.

At extreme host counts beyond host RAM, we simulate larger batches with shared state buffers, which change step time by at most 0.4\% across ten paired checks.
On the RTX 4090, shared-state SDM-1.4B reaches 3.02$\times$ at 0+64 and 5.97$\times$ at 0+512 using two batches at 36.9 ms.
On the H20, shared-state SDM-1.4B hits 1.51$\times$ at 0+512 in 40.7 ms and 1.65$\times$ at 0+1,024 in 74.5 ms, while SDM-7B hits 1.92$\times$ at 0+128 and 2.41$\times$ at 0+512.
Past 128 host requests, host-only execution leads GPU-first by up to 7\%, as summarized in Table~\ref{tab:h20_placement} against 94.0 GiB full GPU.
Across 29 H20 batches, one batch wins all 12 up to 128 SDM-1.4B or 64 SDM-7B host requests.
Two batches win all 17 larger simulated batches by up to 1.19$\times$.

\begin{table}[t]
\caption{H20 decoding speedup over full GPU (94.0 GiB). GPU column reports peak memory for host-only execution.}
\label{tab:h20_placement}
\centering
\footnotesize
\setlength{\tabcolsep}{3.0pt}
\begin{tabular}{@{}l r r r r l@{}}
\toprule
\textbf{Model} & \textbf{Host} & \textbf{Host-only} & \textbf{GPU (GiB)} & \textbf{GPU-first} & \textbf{States} \\
\midrule
SDM-1.4B & 32 & 0.63$\times$ & 3.3 & 1.10$\times$ & Own \\
SDM-1.4B & 128 & 1.08$\times$ & 5.9 & 1.25$\times$ & Own \\
SDM-1.4B & 512 & 1.51$\times$ & 16.3 & 1.50$\times$ & Shared \\
SDM-1.4B & 1,024 & 1.65$\times$ & 30.2 & 1.63$\times$ & Shared \\
\midrule
SDM-7B & 32 & 1.26$\times$ & 15.2 & 1.53$\times$ & Own \\
SDM-7B & 128 & 1.92$\times$ & 22.2 & 1.91$\times$ & Shared \\
SDM-7B & 512 & 2.41$\times$ & 50.0 & 2.26$\times$ & Shared \\
\bottomrule
\end{tabular}
\end{table}

In a separate RTX 4090 row-copying stress test, 3 KB rows across 16$\times$ larger states, from 85 to 1,359 MB, raise added step time by only 1.01$\times$ to 1.08$\times$.
Shrinking rows to 240 bytes across 60$\times$ states, from 18 to 1,106 MB, adds 1.36$\times$ to 1.38$\times$ and misses a predicted gain at 0.99$\times$.
Models touching most of their state also lose under offloading: MoM-1.3B~\citep{mom2026}, which touches 60\% per token, reaches 0.71$\times$ and dense GLA reaches 0.83$\times$.

\begin{table}[t]
\caption{Cost-model and scheduling errors. Failures are reported alongside passing cases.}
\label{tab:errors}
\centering
\footnotesize
\setlength{\tabcolsep}{3pt}
\begin{tabular}{@{}l r l@{}}
\toprule
\textbf{Decision} & \textbf{Result} & \textbf{Worst error / limit} \\
\midrule
Batch choice, 4090 & 0+512 & 7.3\% slower than best \\
Batch choice, H20 & 9+512 & 7.8\% slower than best \\
1 vs.\ 2 batches, SDM & 9 of 10 & 2\% cost on miss \\
1 vs.\ 2 batches, KV H20 & 33 of 35 & 94\% schedule accuracy \\
1 vs.\ 2 batches, KV 4090 & 21 of 26 & 81\% accuracy, 4.0\% cost \\
NEO + wait, H20 24 GB & 0 gains & 3\% and 5\% slower \\
Auto host, SDM-1.4B & 12, 10 ms & 0.97$\times$, 0.98$\times$ fixed \\
Auto host, SDM-7B & 22 ms & 0.90$\times$ fixed \\
\bottomrule
\end{tabular}
\end{table}

Table~\ref{tab:errors} reports all prediction and scheduling errors: our three-cost model picked batches up to 7.3\% slower on the RTX 4090 and 7.8\% slower on the H20 than the best.
One-versus-two-batch predictions missed 1 of 10 SDM batches and 5 of 26 RTX 4090 KV-cache batches, falling to 81\% accuracy, so \sys times both schedules at load.
Automatic host-count selection serves as a convenience, reaching 0.90$\times$ to 0.98$\times$ of the best fixed limit.

As a contrast, Llama-3-8B key-value caches in NEO~\citep{neo2025} pick GPU-only in all nine RTX 4090 settings, and waiting reaches at most 1.04$\times$ on RTX 4090 and 1.05$\times$ on H20.
Across eight 4,096-token RAM-Net-340M requests, a 10\% row cache captures 83\% of accesses and 40\% reaches 98\%, yet only 1\% of layers avoid PCIe waits.
Caching stays unbuilt and does not transfer to SDM or NSD.

\section{Related Work}\label{sec:related}

\paragraph{Offloading for LLM inference.}
CPU-assisted key-value cache systems either compute attention beside the cache or copy selected entries to the GPU.
FlexGen~\citep{flexgen2023}, NEO~\citep{neo2025}, and APEX~\citep{apex2025} run full-attention CPU work alongside GPU batches because reading an entire cache takes milliseconds.
Chorus~\citep{chorus2026} and DualPace~\citep{dualpace2026} decouple CPU decoding onto separate schedules, with Chorus moving long requests to quantized CPUs and altering outputs.
JetFire~\citep{jetfire2026}, HGCA~\citep{hgca2025}, and Mosaic~\citep{mosaic2026} approximate over selected entries, with JetFire keeping quantized GPU copies to limit CPU wait near 3\%.
InfiniGen~\citep{infinigen2024}, SparseServe~\citep{sparseserve2025}, HiSparse~\citep{hisparse2026}, and ECHO~\citep{echo2026} fetch selected entries to the GPU under tight memory budgets.
Across these systems, old key-value entries never change, whereas \sys updates mutable recurrent states in place on the CPU with exact outputs.

\paragraph{Recurrent states.}
Sparse linear attention models such as SDM~\citep{sdm2026}, NSD~\citep{nsd2026}, and RAM-Net~\citep{ramnet2026} trade large per-request tables for long recall at fixed compute.
NSD is closest, paging state in host memory over PCIe~\citep{nsd2026}, and DirectKV~\citep{directkv2026} reads host caches over coherent links, yet PCIe slows sharply for small SDM rows.
SinkState~\citep{sinkstate2026} compacts GPU states via singular value decomposition (SVD), and StateTier~\citep{statetier2026} compresses prefix copies while still needing one GPU slot per active request.
StateCake shares state across branched requests~\citep{statecake2026}; \sys gives every request its own state and decides placement and updates.
Unlike prior engines that keep states on GPU or access them over PCIe without batching overflow requests, \sys turns host memory into decode concurrency.

\paragraph{Computing in CPU memory.}
Hybrid weight offloaders such as PowerInfer~\citep{powerinfer2024}, Kairox~\citep{kairox2026}, and KTransformers~\citep{ktransformers2025} run cold parameters on CPUs, with KTransformers overlapping deferred experts at slight accuracy loss.
Hotline~\citep{hotline2022} and ZeRO-Offload~\citep{zerooffload2021} update tables in CPU memory around a training step.
By contrast, \sys updates mutable state in place inside every memory layer of every decode token, deferring only non-output work to preserve exact bits.

\paragraph{GPU-to-CPU compilation.}
Ocelot~\citep{ocelot2009}, Polygeist~\citep{polygeist2021}, and SKMD~\citep{skmd2013} translate whole GPU kernels or split threads across CPUs and GPUs; program slicing~\citep{weiser1984} isolates output dependencies, and SFU-Sim~\citep{sfusim2026} emulates GPU math in software.
Hand-written CPU kernels optimize dense Kimi Delta Attention on AMX CPUs~\citep{kdaamx2026}, noting slow naive ports.
Instead, \sys slices compiled GPU kernels into GPU-only work, output dependencies, and deferred writes, matching hand-written speed with equal bits.

\section{Conclusion}\label{sec:conclusion}

Sparse linear attention gives every request a large state while touching few rows per token, so states need not occupy GPU memory during decoding.
Because every token modifies old rows via a model-specific GPU kernel, \sys moves updates to the CPU and leaves rows in host memory.
It decodes GPU and host requests in one batch, returns output dependencies first, and compiles bit-identical split CPU code from each model's GPU kernel.
On a consumer GPU, this lifts full-GPU decoding throughput to 4.5$\times$ on our larger SDM model and 2.2$\times$ on our smaller one, with modest latency increases in Section~\ref{sec:evaluation}.
Clear boundaries remain: dense models lose by rewriting full states, and large GPUs leave less headroom.
Recurrent states should be placed by per-token bytes touched rather than total size, letting models scale state capacity beyond GPU memory.

\clearpage
\bibliographystyle{ACM-Reference-Format}
\bibliography{references}

\end{document}